\documentclass[letterpaper]{article}

\usepackage{aaai2027}
\usepackage[hyphens]{url}
\usepackage{graphicx}
\usepackage{natbib}
\usepackage{caption}
\usepackage{amsmath,booktabs,xspace}
\usepackage{multirow,siunitx,adjustbox}
\nocopyright
\newcommand{\tupair}{TUPaIR\xspace}
\newcommand{\srf}[1]{#1}

\title{TUPaIR: Tenant Unaware Prediction and Informed Routing for Canvassing Households at Risk for Eviction}
\author{
    Yiran Liu\textsuperscript{\rm 1},
    Shafkat Farabi\textsuperscript{\rm 2}\equalcontrib,
    Gaurab Pokharel\textsuperscript{\rm 2}\equalcontrib,
    Alex DiChristofano\textsuperscript{\rm 1},
    Tasfia~Mashiat\textsuperscript{\rm 3},\\
    Naren Ramakrishnan\textsuperscript{\rm 2},
    Patrick J. Fowler\textsuperscript{\rm 1}\corresponding,
    Sanmay Das\textsuperscript{\rm 2}\corresponding
}
\affiliations{
    \textsuperscript{\rm 1}Washington University in St. Louis\\
    \textsuperscript{\rm 2}Virginia Tech\\
    \textsuperscript{\rm 3}University of Iowa\\
    yiranl@wustl.edu, mfarabi@vt.edu, gaurab@vt.edu, a.dichristofano@wustl.edu,\\
    tasfia-mashiat@uiowa.edu, naren@vt.edu, pjfowler@wustl.edu, sanmay@vt.edu
}
\begin{document}
\maketitle

\begin{abstract}
There is increasing interest among municipalities in using eviction-risk predictions to allocate canvassers who conduct door-to-door outreach for tenants in high-risk properties. These predictions are typically tenant-unaware: they rely on property-, owner-, and neighborhood-level information because tenant data are often unavailable to governments, and using them raises fairness and procedural concerns. Existing risk-score targeting, however, disproportionately prioritizes large properties, where the probability of at least one filing is naturally higher because more units are exposed. This can exclude smaller rental properties and concentrate outreach geographically. We introduce \tupair (Tenant-Unaware Prediction and Informed Routing), which converts property-level predictions into an outreach priority score that accounts for the expected number of filings reached per unit visited. We operationalize this score through 1) priority-based select-then-route targeting and 2) orienteering-style route optimization under fixed staff-hour budgets. Using linked administrative records for 31,360 multiunit properties in St. Louis, MO, we evaluated policies with temporally separated six-month outcome windows. In the prospective evaluation period, with budgets of 500 and 1,000 staff-hours, \tupair discovers 47.9--48.5\% more observed future eviction filing records per 100 realized staff-hours than risk-score targeting built on the same expanded feature set. %
Using TUPaIR, with a budget of 5,000 hours, priority targeting reaches 247 census tracts rather than 142 under previous methods. Results show that translating predictions into service-cost-aware allocation decisions can matter more than modest improvements in predictive accuracy alone, with implications for other resource-constrained outreach programs.
\end{abstract}

\section{Introduction}
\label{sec:introduction}

Homelessness remains a persistent challenge for communities across the United States, and tenant eviction is a primary catalyst \cite{desmond2016evicted,fowler2019solving}. Local and state governments fund assistance that can keep at-risk households housed, but tenants often do not know that this help exists or how to seek it before a court filing \cite{Robinson_2019}. Housing advocates rely on broad heuristics, such as targeting low-income neighborhoods or areas with historically high eviction rates \cite{Mashiat_DiChristofano_Fowler_Das_2024}. Door-to-door canvassing, in which outreach workers visit tenants within properties at risk of eviction and connect them with these resources, is a promising way to close this gap \cite{steinkamp2023maximizing}. But preventive outreach raises two questions: Which properties are likely to have eviction filings? Given limited staff time, which properties should canvassers visit, and in what order? We connect these questions by turning property-level predictions into a unit-aware priority score that estimates how many filings outreach could reach per apartment canvassed. We then use an orienteering formulation to choose which buildings to visit and in what order within a staff-hour budget.

In practice, tenant canvassing must rely on predictions that exclude tenant-level features; we call \srf{such} predictions \emph{tenant-unaware}. The constraint is partly practical: direct early-warning signals, such as irregularities in rent payment or landlord--tenant conflict \cite{Humphries_Mader_Tannenbaum_Van_Dijk_2019}, are generally unavailable to local housing advocates and governments. It is also ethical. Scoring identifiable households raises fairness and procedural concerns and imports surveillance-style data practices into an initiative whose effectiveness depends on trust. Property-level scoring instead targets places rather than people, but because it cannot identify which household within a property is at risk, canvassers must visit every unit at a selected property.

\begin{figure*}[ht]
\centering
\resizebox{0.85\textwidth}{!}{%
\setlength{\unitlength}{1bp}%
\begin{picture}(431.7,117.3)
\put(0,0){\includegraphics[width=431.7bp]{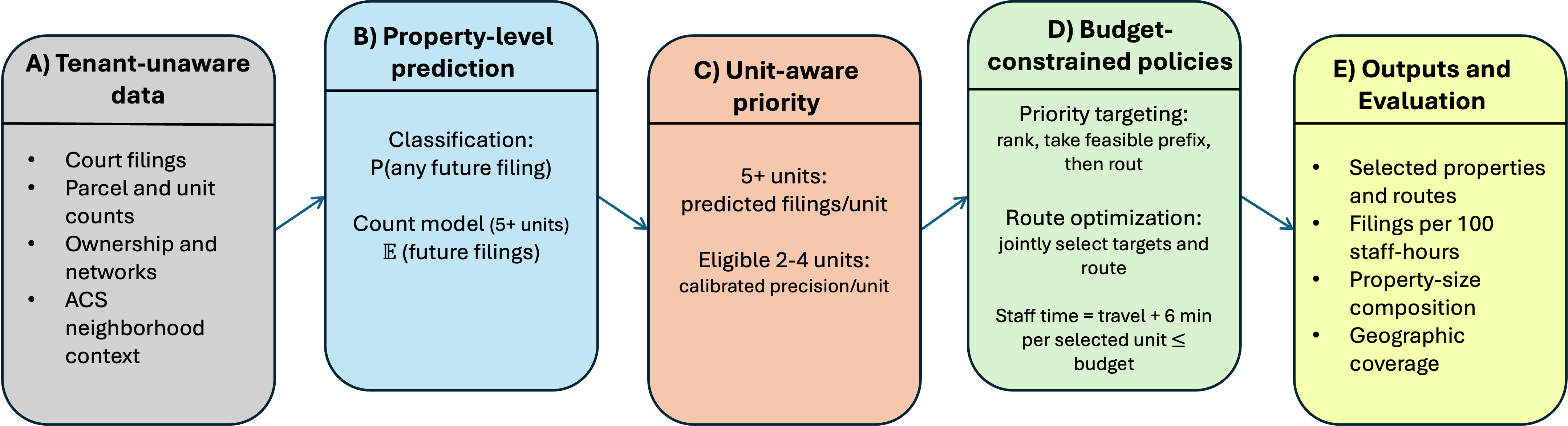}}
\put(286,69){\color[RGB]{217,242,208}\rule{36bp}{6.3bp}}
\put(304,70.5){\makebox(0,0)[b]{\sffamily\fontsize{4.75bp}{5.4bp}\selectfont then route}}
\end{picture}}
\caption{Overview of the \tupair pipeline. Tenant-unaware property, owner, court, and neighborhood data support classification and count prediction, which are converted into unit-aware priority score\srf{s} and deployed through two policies constrained by travel \srf{time} and per-unit service time. Evaluation uses observed future filings instead of predicted outcomes.}
\label{fig:tupair-overview}
\end{figure*}

Closest to our work, \citet{Mashiat_DiChristofano_Fowler_Das_2024} link administrative records from St. Louis and show that tenant-unaware, property-level risk scores can direct canvassing far more precisely than geographic heuristics. Their strategy, NEO-T-O, ranks multi-unit properties by predicted filing risk and routes canvassers through the top-ranked set within a staff-time budget that charges for travel and for the service time each unit requires. However, NEO-T-O ranks properties by the probability of at least one future filing, and that probability rises mechanically with building size. For instance, a near-certain filing \textit{somewhere} in a 40-unit building provides a poor return on the four staff-hours that building costs to canvass at six minutes per unit. Several smaller high-risk buildings with filings could be reached in the same time. Under a constrained budget, the quantity that should drive selection is the \textit{expected number of filings reached per hour of effort}.

Building on the NEO-T-O framework, we introduce \tupair (Tenant-Unaware Prediction and Informed Routing). We use the same budget and routing mechanisms as NEO-T-O for multi-unit properties, while converting property-level predictions into \emph{unit-aware} priority scores. Priority scores serve as a proxy for the expected number of eviction filings reached per unit visited. Because filing-count prediction is less reliable for smaller properties, \tupair applies a \emph{small-property rule} for two-to-four-unit properties: only those in the top risk decile for their size are eligible, valued at that group's observed filing rate. A \emph{large-property rule} for properties with five or more units uses predicted eviction counts. \tupair is deployed through two budget-constrained policies: \srf{(i) \textbf{Priority targeting}}, which ranks properties by score and routes canvassers through the most feasible ranked set, and \srf{(ii) \textbf{Route optimization}}, which treats deployment as an orienteering problem, jointly choosing which properties to visit and in what order. Figure~\ref{fig:tupair-overview} shows how the same predictions inform both policies.

We evaluate \tupair on linked administrative and public records for 31{,}360 rental properties with two or more units in St. Louis, Missouri. For each property, we use 12 months of records to predict filings in the following six months. After fitting the models on an earlier period, we use T1 filings both to calibrate the small-property rule and to evaluate outreach. In T2, we evaluate outreach on new filings without refitting the models or recalibrating the rule.  At 500 and 1{,}000 staff-hours in T2, both \tupair policies reach 47.9--48.5\% more filings per 100 realized staff-hours than risk ranking with the same expanded features. This advantage shrinks as the budget grows. Notably, \tupair also changes where outreach goes: at a 5{,}000-hour budget, it reaches 247 census tracts versus 142, while serving a similar number of units.
The tracts reached by \tupair have larger shares of renters and Black residents, populations disproportionately affected by eviction \cite{desmond2016evicted}. Note that we present these as simulated opportunities for outreach, not evidence that individual tenants received help. Our main contributions are as follows:

\begin{itemize}
\item We introduce \tupair, which selects multi-unit properties based on a priority score that accounts for the expected number of eviction filings reached per unit visited. The score uses predicted filing counts where they are reliable (properties with five or more units) and a calibrated high-risk filing rate for two-to-four-unit buildings. It deploys these rankings through two policies: priority targeting, which ranks properties and then routes through them, and an orienteering formulation, which chooses properties and their visit order jointly.
\item We compare both policies against the prior approach of ranking properties by raw filing risk, giving every policy the same staff-hour budget. We repeat the comparison with a weaker and a richer prediction model, showing that the gains come from changing the selection objective, not merely from better predictions.
\item We show that unit-aware selection finds the most filings when budgets are tightest, and that it spreads a similar amount of unit-level service across roughly ten times as many properties and far more neighborhoods.
\end{itemize}

\section{Related Work}
\label{sec:background}

The lack of affordable housing has produced a severe eviction crisis, with millions of households at risk of eviction each year \cite{gromisEstimatingEvictionPrevalence2022,marccal2023feedback}. Eviction is not only a condition of poverty, but a fundamental cause of it, catalyzing adverse health outcomes, unemployment, and homelessness, and disproportionately affecting low-income minority households \cite{desmond2016evicted,desmond2022unaffordable}. Landlords may also use the threat of filing strategically against tenants \cite{garboden2019serial}. Because these harms accumulate well before a case reaches the courts, interventions that connect with tenants early carry particular value. In response, municipal governments and social service agencies have increasingly turned to data-driven allocation of limited prevention resources: \citet{kube2019allocating} prioritize homelessness interventions using counterfactual predictions; subsequent work investigates eviction prediction and equitable, capacity-constrained resource allocation \cite{azizi2018designing,kube2023community,mashiat2025pays}. More recent work examines how caseworker discretion interacts with algorithmic prioritization \cite{pokharel2024discretionary, pokharel2026budgeting}. This literature, however, largely addresses which households or regions should receive which resource. Canvassing poses a complementary allocation problem: the resource is outreach labor itself, which must be deployed across space and time.

Within eviction prediction specifically, recent work has moved beyond broad geographic heuristics toward finer spatial granularity: census-level forecasts of at-risk tenants \cite{tabar2022forecasting}, building-level prediction of landlord harassment in New York City \cite{ye2019using}, and property-level risk prediction in St. Louis integrating tax assessments, court records, and census data \cite{Mashiat_DiChristofano_Fowler_Das_2024}. This line of research relies on place-based rather than tenant-level predictors, making it compatible with the practical and ethical tenant-unaware constraint we formalize in this work.

Although accurate eviction prediction is important for tenant canvassing, prediction accuracy alone does not determine how outreach resources should be allocated. Recent work formalizes this gap: prediction-based allocation is valuable under particular inequality and budget regimes \cite{shirali}, outcome prediction alone generally cannot identify the best action \citep{actionabilityofoutcomeprediction}, and beneficial downstream outcomes require connecting predictions to the costs and effects of the intervention \cite{Athey,kube2019allocating,ATHEY2025105945}. Our work addresses the cost side of this gap: the same prediction implies a very different value per hour of outreach depending on how much service a property demands.

Recent work in the eviction-prevention literature has also begun to examine mechanisms for allocating interventions alongside risk prediction \cite{kube2023community,geospatioal,mashiat2025pays}.
Our benchmark, NEO-T-O \citep{Mashiat_DiChristofano_Fowler_Das_2024}, ranks properties by the probability of any filing and routes through the highest-ranked set the budget allows. Because the ranking does not account for the number of units canvassed, NEO-T-O favors large buildings.

A traveling-salesperson formulation minimizes travel through a fixed set of stops \cite{TSP}; orienteering chooses both the stops and their order under a time budget \cite{orient}. For canvassing, even nearby buildings can differ substantially in service time. We therefore evaluate predictions by the outreach decisions they support \cite{wilder2019melding}.

Building on NEO-T-O, \tupair changes the selection objective from unadjusted classification risk to expected filings per unit visited. This per-unit priority score is a benefit-to-cost ratio analogous to the standard greedy heuristic for a budget-constrained knapsack problem, while the subsequent routing stage additionally accounts for spatial travel costs. This perspective is formalized in the predict-then-optimize and decision-focused learning literatures \cite{shah2022decision}; \tupair takes the modular route, keeping the predictive models fixed and changing only how their outputs are converted into decisions.
In NEO-T-O, unit count enters the cost of a visit but not the ranking criterion.

\section{Methods}
\label{sec:methods}

We study preventive eviction outreach in St. Louis, Missouri. Following \citet{Mashiat_DiChristofano_Fowler_Das_2024}, we focus on rental properties with two or more units, since those experience evictions at much higher rates than single-unit properties. Our sample includes 31,360 multi-unit rental properties. In our outreach model, canvassers visit every unit at each selected property, so the time spent canvassing a building depends on its number of units.

\paragraph{Data sources, temporal splits, and prediction.}
We link: (1) eviction-court filing records with valid filing dates
and property identifiers; (2) parcel, tax-assessment, address, and geographic
records describing properties and unit counts; (3) ownership, property
transfer, foreclosure, vacancy, attorney, and plaintiff records; and (4) 2021
American Community Survey (ACS) neighborhood characteristics.%
\footnote{The ACS data are available at \url{https://www.census.gov/programs-surveys/acs/data.html}. Our data-sharing agreement prohibits public release of some partner records. }
Appendix~\ref{app:model-optimization-details} describes the data sources.%

We use three temporally ordered splits (train, T1, T2), each pairing a 12-month feature window with the non-overlapping six-month outcome window that follows it. We fit the predictive models on the training split. T1 filings serve both to calibrate the small-property rule (Section~\ref{subsec:unit-aware-priority}) and to evaluate outreach. T2 uses the T1 calibration unchanged; no T2 outcomes are used to fit the models or set the rule. Owner-dependent features are constructed separately for each feature window from historical ownership data.

\begin{center}
\small
\setlength{\tabcolsep}{2pt}
\begin{tabular}{@{}llll@{}}
\toprule
 Split & Features & Calibration & Outcomes \\
\midrule
Train & Apr 2023--Mar 2024 & None & Apr--Sep 2024 \\
T1 & Apr 2024--Mar 2025 & Apr--Sep 2025 & Apr--Sep 2025 \\
T2 & Oct 2024--Sep 2025 & Apr--Sep 2025 & Oct 2025--Mar 2026 \\
\bottomrule
\end{tabular}
\end{center}

\noindent The outcome equals one when a property has at least one
filing in the corresponding outcome window; the count outcome is the number
of filing records associated with that property in the window.

\subsection{Features and Predictive Models}
\label{subsec:features_and_models}
The \emph{baseline} model uses the 50 features of \citet{Mashiat_DiChristofano_Fowler_Das_2024}: 24 neighborhood measures, 17 filing-history measures, unit count, and eight owner characteristics. The \emph{expanded} model adds 67 features covering property and owner filing patterns, ownership history, plaintiff and attorney networks, neighborhood and portfolio geography, and property distress. Appendix~\ref{app:model-optimization-details} summarizes the predictor families. We compare both feature sets to distinguish gains from prediction from those due to the allocation rule.
The network features record an owner's previous links to plaintiffs and attorneys in filing records, including repeated use of high-volume attorneys.

\paragraph{Classification model.}
We train one XGBoost classifier per feature regime to estimate the probability that a property has at least one eviction filing in the next six months. XGBoost keeps the prediction stage directly comparable with NEO-T-O, which adopted it over random forests and a feedforward neural network \cite{Mashiat_DiChristofano_Fowler_Das_2024}. Hyperparameters are tuned by five-fold shuffled stratified cross-validation on the training split: we search 32 settings and keep the one with the highest mean average precision. See Appendix~\ref{app:model-optimization-details} for the classifier search space and selected settings.

\paragraph{Count-regression model.}
For properties with at least five units, where filing counts are frequent enough to model directly, we fit XGBoost Poisson regressions predicting the number of filing records in the outcome window.  We fit one model per feature regime on the same 3,719-property training universe; the expanded model supplies the counts \tupair uses. Hyperparameters are again selected by five-fold cross-validation, this time minimizing MAE, since a handful of very large buildings would otherwise dominate a squared-error criterion.  See Appendix~\ref{app:model-optimization-details} for the count-model specifications.

\subsection{Unit-Aware Outreach Priority}
\label{subsec:unit-aware-priority}
A classifier answers whether a property will have any filing; a canvassing policy needs to know what a visit is worth, and a visit costs six minutes for every unit at the property. We therefore score each property by its expected number of filings per unit visited. Let $u_i$ denote the number of units at property $i$, $r_i$ its expanded-model classification risk, and $\widehat{c}_i$ its regression-predicted filing count.

For properties with at least five units the score is simply $\widehat{c}_i/u_i$. Because the count model is fit only where filings are frequent enough to model directly, two-to-four-unit properties need a substitute. We construct one from the classifier. Within each unit band $b\in\{2,3,4\}$, let $q_b$ be the lower-interpolated empirical 90th percentile of T1 classification-risk scores in that band, and let $\widehat{p}_b$ be the observed filing rate among T1 properties at or above it:
\begin{equation*}
\widehat{p}_b =
\frac{
\left|\left\{
j\in\mathcal{T}_1:
u_j=b,\ r_j\geq q_b,\ y_j=1
\right\}\right|
}{
\left|\left\{
j\in\mathcal{T}_1:
u_j=b,\ r_j\geq q_b
\right\}\right|
},
\end{equation*}
\noindent where $y_j=1$ indicates at least one filing in the T1 outcome window. %
Here $\mathcal{T}_1$ indexes calibration properties. We freeze $q_b$ and $\widehat p_b$ before T2.\footnote{Note that we use each band's observed filing rate directly, which can yield noisy estimates when few properties meet the cutoff. Techniques like empirical Bayes smoothing could reduce this variability by pulling rates toward a common mean estimated from comparable bands, with more weight on that mean for smaller samples.} The candidate set $\mathcal C$ includes all properties with at least five units and only those smaller properties meeting their band cutoff. For $i\in\mathcal C$, define
\begin{equation}
s_i =
\begin{cases}
\widehat{c}_i/u_i, & u_i \geq 5,\\
\widehat{p}_{u_i}/u_i, & u_i \in \{2,3,4\},\ r_i \geq q_{u_i}.
\end{cases}
\label{eq:unit-aware-score}
\end{equation}
At a constant service time per unit, ranking by $s_i$ is equivalent to ranking by estimated yield per hour of direct service. For small properties the numerator is the probability of any filing, a proxy that does not count repeat filings.

Priority targeting uses $s_i$ directly. Route optimization cannot, because an orienteering solver needs an additive reward per stop. Multiplying back by unit count gives us that reward:

{
\begin{equation}
  v_i = u_i s_i,\qquad i\in\mathcal C .
  \label{eq:property-reward}
\end{equation}}%
The solver adds $v_i$ across selected properties and considers both service and travel in the time constraint.

\subsection{Outreach Policies and Routing}
\label{subsec:routing}
We compare four policies that differ only in how properties are chosen. \textbf{NEO-T-O} ranks all properties by classification risk and is the prior-work benchmark; we run it with both the expanded and the baseline predictor, the latter as a sensitivity check. \textbf{\tupair priority targeting} ranks the candidate set $\mathcal{C}$ by the unit-aware score $s_i$. The two NEO-T-O variants and priority targeting are select-then-route policies: each takes the best-ranked set that fits the budget and then routes through it. \textbf{\tupair route optimization} instead treats deployment as a prize-collecting orienteering problem over the 5{,}000 highest-priority candidates, with $v_i$ as the reward, choosing properties and their visit order jointly.

We estimate six minutes of service per unit from community partners' canvassing records. All policies use the NEO-T-O travel-time function. Final distances use WGS84 geodesics for select-then-route and the haversine formula for route optimization. We charge only travel between stops and check each route against the budget using unrounded times.

The select-then-route policies build their routes in two steps: a binary search with a nearest-neighbor travel approximation identifies a candidate ranked prefix, and a single-vehicle OR-Tools traveling-salesperson solver \citep{perron_furnon_ortools_2026} %
orders the stops. We adjust the prefix to fit the budget. Route optimization starts from the feasible priority-targeting route, is required to collect at least as much reward, and improves it with an OR-Tools prize-collecting heuristic under a fixed 20-second solve limit; %
optimality is not guaranteed. Duplicate solves returned identical routes, and raising the limit to 60 seconds left the T2 500- and 1{,}000-hour results unchanged. Appendix~\ref{app:model-optimization-details} describes selection, rounding, reward scaling, and solver settings.

\begin{table*}[t]
\centering
\small
\begin{tabular*}{\textwidth}{@{\extracolsep{\fill}}lrcccc@{}}
\toprule
 Period & Hours & NEO-T-O & NEO-T-O & TUPaIR & TUPaIR\\
 & & (baseline features) & (expanded features) & route optimization & priority targeting\\
\midrule
T1 & 500 & 104.7 & 112.9 & 154.9 & \textbf{155.6} \\
T1 & 1,000 & 102.3 & 98.6 & 136.3 & \textbf{138.2} \\
T1 & 2,500 & 85.3 & 83.2 & \textbf{99.2} & \textbf{99.2} \\
T1 & 5,000 & 65.5 & 65.8 & \textbf{72.3} & \textbf{72.3} \\
T1 & Ref. & 41.2 & 42.1 & \textbf{44.1} & 43.3 \\
\midrule
T2 & 500 & 89.5 & 100.9 & \textbf{149.8} & \textbf{149.8} \\
T2 & 1,000 & 90.4 & 88.3 & \textbf{130.6} & \textbf{130.6} \\
T2 & 2,500 & 83.4 & 78.7 & 95.7 & \textbf{95.8} \\
T2 & 5,000 & 63.8 & 63.4 & \textbf{70.0} & \textbf{70.0} \\
T2 & Ref. & 40.0 & 40.9 & \textbf{43.4} & 42.1 \\
\bottomrule
\end{tabular*}
\caption{Discovered eviction filings per 100 staff-hours by evaluation window and outreach budget; the best value in each row is bold. Both unit-aware \tupair policies outperform both NEO-T-O variants at every fixed budget. Ref.\ denotes the full risk-score budget.}
\label{tab:filing-results}
\end{table*}

We evaluate every policy at staffing budgets of 500, 1{,}000, 2{,}500, and 5{,}000 hours, and at a reference budget: the realized service-plus-travel effort required to visit every property with an expanded-model classification score of at least 0.135. This threshold defines only this reference budget and filters nothing else.

\subsection{Outcome Evaluation and Distributional Analyses}

The primary outcome for every policy and budget is the number of \emph{observed} future eviction filing records at visited properties per 100 realized staff-hours (i.e., per 100 hours of travel and service actually expended). Predictions decide which properties are visited; they play no role in scoring the outcome. We also compare the unit-size composition of the 1{,}000 highest-ranked T2 properties under NEO-T-O (expanded features) and \tupair priority targeting. We aggregate each policy's selected units to census tracts and summarize tract ACS characteristics weighted by their share of selected units. These analyses describe the distribution of outreach.

\section{Results}
\label{sec:results}

\begin{figure}[th]
\centering
\resizebox{0.7\columnwidth}{!}{%
\setlength{\unitlength}{1bp}%
\begin{picture}(226.22,164.35)
\put(0,0){\includegraphics[trim=0 0 0 11.5bp,clip]{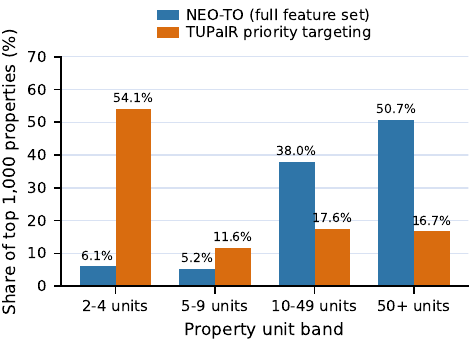}}
\put(75.18,154.72){\color[RGB]{47,117,168}\rule{10.8bp}{5.04bp}}
\put(89.58,154.72){\sffamily\fontsize{7.6bp}{8.5bp}\selectfont NEO-T-O (expanded features)}
\end{picture}}
\caption{Property-size composition of the top 1,000 T2 outreach priorities under NEO-T-O (expanded features) risk-score ranking and \tupair unit-aware priority ranking. This comparison is not conditioned on a staff-hour budget. \tupair shifts priority from predominantly large properties toward a broader property-size mix.}
\label{fig:top1000-unit-composition}
\end{figure}

In T2, count-regression $R^2$ for the expanded model increased with property size: 0.135 for properties with 5--9 units, 0.445 for 10--49 units, and 0.733 for 50 or more units. Across all properties with at least five units, predicted and observed filing counts were strongly correlated in T1 ($r=0.865$) and T2 ($r=0.878$). Appendix~\ref{app:prediction-diagnostics} reports results by property size and compares predicted with observed filing counts.

\begin{figure*}
\centering
\resizebox{0.8\textwidth}{!}{%
\setlength{\unitlength}{1bp}%
\begin{picture}(766.30,391.98)
\put(0,0){\includegraphics[trim=0 0 0 33.8bp,clip]{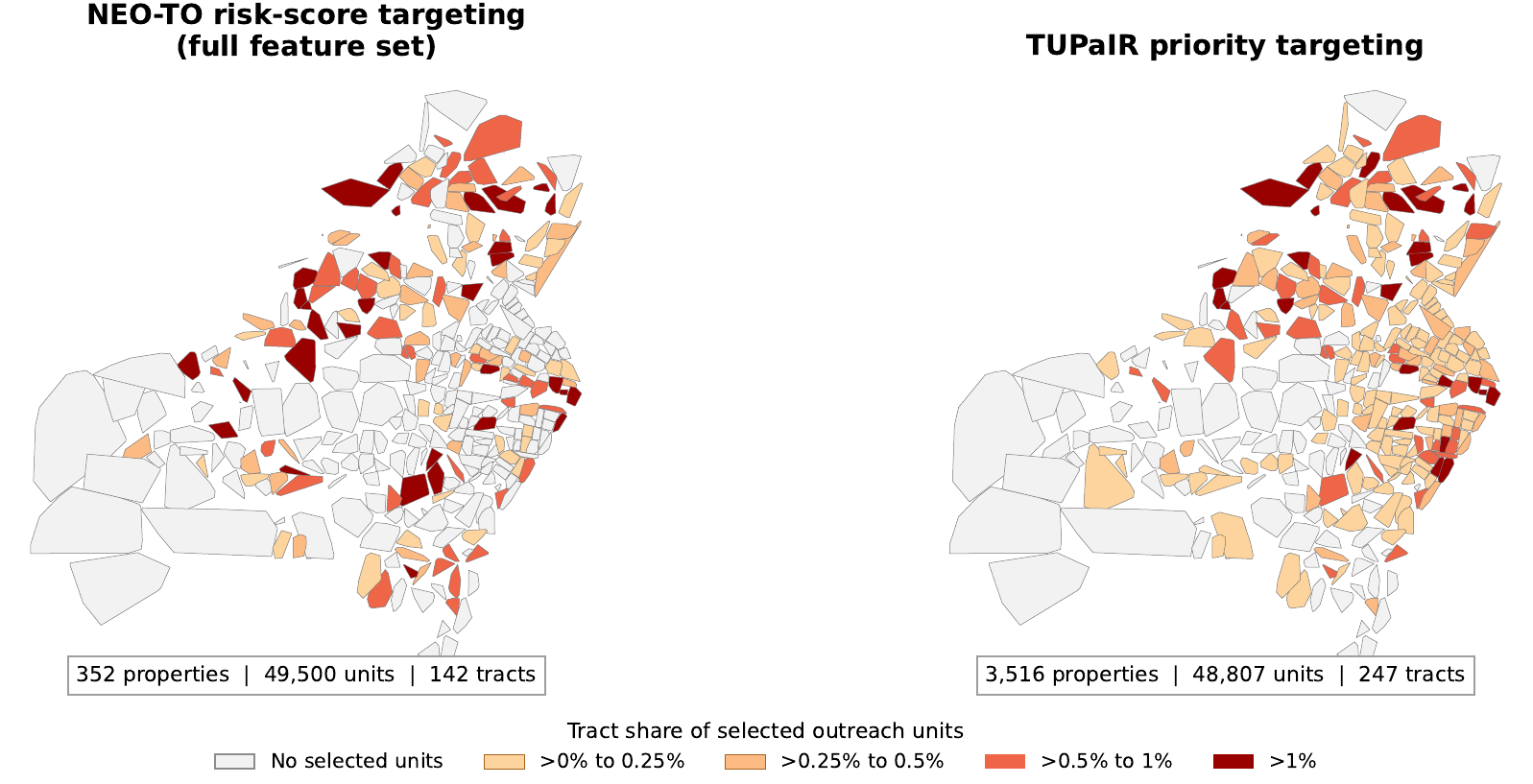}}
\put(153.3,379.9){\makebox(0,0)[b]{\sffamily\bfseries\fontsize{14bp}{16bp}\selectfont NEO-T-O risk-score targeting}}
\put(153.3,364.1){\makebox(0,0)[b]{\sffamily\bfseries\fontsize{14bp}{16bp}\selectfont(expanded features)}}
\put(613.0,364.1){\makebox(0,0)[b]{\sffamily\bfseries\fontsize{14bp}{16bp}\selectfont TUPaIR priority targeting}}
\end{picture}}
\caption{Geographic allocation of outreach in the T2 prospective window under a 5,000-hour staff budget, comparing NEO-T-O with \tupair unit-aware priority targeting. Color represents each census tract's share of selected housing units and therefore its share of direct six-minute-per-unit outreach effort.}
\label{fig:geographic-coverage}
\end{figure*}

\begin{table*}[t]
\centering
\small
\begin{tabular*}{\textwidth}{@{\extracolsep{\fill}}lrrrrr@{}}
\toprule
Policy & \shortstack{Census tracts\\canvassed} & \shortstack{Selected\\units} & \shortstack{Renter\\population (\%)} & \shortstack{Vacancy\\rate (\%)} & \shortstack{Black\\population (\%)}\\
\midrule
NEO-T-O (expanded features) & 30 & 9,813 & 51.6 & 10.9 & 51.4\\
NEO-T-O (baseline features) & 34 & 9,865 & 50.5 & 11.0 & 43.0\\
TUPaIR priority targeting & 70 & 9,816 & 58.9 & 14.4 & 63.3\\
TUPaIR route optimization & 70 & 9,818 & 58.9 & 14.4 & 63.3\\
\bottomrule
\end{tabular*}
\caption{Neighborhood characteristics of census tracts canvassed at T2 under a 1,000-hour staff budget, weighted by the number of selected units in each tract. Both \tupair policies reach more tracts, with higher renter, vacancy, and Black-resident shares, than either NEO-T-O variant. These comparisons describe where outreach goes, not effects on individual residents.}
\label{tab:geographic-coverage}
\end{table*}

For the small-property rule, the T1 top-decile calibration precisions were 8.09\%, 15.15\%, and 17.78\% for properties with two, three, and four units, respectively. Applying the locked T1 thresholds in T2 produced precisions of 7.26\%, 9.25\%, and 17.97\%. The decline for three-unit properties illustrates temporal instability and motivates periodic recalibration as new outcomes become available.

\subsection{Outreach Efficiency}

We compare four outreach policies, NEO-T-O (baseline features), NEO-T-O (expanded features), \tupair route optimization, and \tupair priority targeting, across T1 and T2 under fixed staffing budgets, and report the number of discovered future filings per 100 staff-hours in Table~\ref{tab:filing-results}.\footnote{Since evaluation uses realized evictions, we observe one draw of the outcome process and cannot form CIs over its stochasticity. Appendix~\ref{app:location-shuffle-results} reports CIs over random spatial reassignments of properties, which capture sensitivity to where properties are located; these are uniformly tight.}
Predictions determine which properties are selected but play no role in computing this outcome.

Across a range of fixed staff-hour budgets, both
\tupair policies outperformed both NEO-T-O variants. At the 500-hour budget in T1, \tupair priority targeting and route
optimization improved upon NEO-T-O (expanded features) by 37.8\% and 37.1\%,
respectively. In T2, both policies improved upon NEO-T-O (expanded features) by
approximately 48.5\% at 500 hours. At 1,000 hours, the corresponding T2
improvements were 47.9\% for both policies.

Relative to NEO-T-O (baseline features) at 500 hours, priority targeting and route optimization improved yield by 48.6\% and 47.9\% in T1 and by approximately 67.5\% in T2. %
Filings discovered per 100 realized staff-hours decline as budgets increase because the highest-yield properties are selected first and larger budgets add lower-yield properties. %

Note that, in T2, the sets of properties selected  by the two \tupair policies yield almost identical results. %
This is largely accounted for by spatial clustering of high-risk properties. We present three pieces of evidence for this. First, travel accounted for an average of 2.08\% of staff time for priority targeting and 2.11\% for route optimization. Second, the mean distance from each selected property to its nearest selected neighbor was 59\% shorter than in random groups matched on the number of properties, unit-count categories, and location in St. Louis City or County. Third, a permutation test over where high risk properties are located shows that changing locations changes this result substantively. We randomly reassigned final \tupair priority scores across all properties, holding locations and unit counts fixed. We then repeated selection and routing under both policies. Across three permutations, mean overlap between the two sets of selected properties (intersection over union) fell from 100\% to 83.2\% at 500 hours and from 99.2\% to 89.7\% at 1{,}000 hours. This observation is interesting from a deployment perspective ---when such clustering exists, policies that are simple to both compute and describe may lead to good deployments. We return to this in the Discussion.

\subsection{Property-Size Composition of Targeting}

Figure~\ref{fig:top1000-unit-composition} compares the two priority lists before either is routed. Of the 1{,}000 highest-ranked T2 properties, 54.1\% had two to four units under \tupair priority targeting, compared with 6.1\% under NEO-T-O (expanded features).

 We apply our count-regression model to predict eviction filing counts for properties with five or more units and estimate Spearman's correlation~({$\rho$}) with the classification risk. A correlation of {$\rho = 0.948$} for both T1 and T2 indicates that \tupair's different targeting pattern does not arise from an unrelated second prediction signal, but rather emerges from converting predicted filing counts into expected filings per unit and applying the calibrated small-property rule.
Additionally, for the top {$1,000$} properties selected at T2 by NEO-T-O and \tupair (priority targeting), we estimate the Spearman correlation between the classification risk and the final \tupair priority score to be {$0.609$}. The two top-{$1,000$} lists share only 402 properties (Jaccard similarity 0.252). The median property of NEO-T-O had {$50$} units, whereas for \tupair, it had only {$4$} units.

\subsection{Geographic Coverage of Outreach}\label{sec:geo_coverage}

Figure~\ref{fig:geographic-coverage} highlights the geographic difference between NEO-T-O and \tupair priority targeting with a budget of {$5,000$} staff-hours. NEO-T-O selects {$352$} properties containing {$49,500$} units across {$142$} census tracts. \tupair priority targeting selects {$3,516$} properties containing {$48,807$} units across {$247$} tracts. The two policies spend about the same amount of time canvassing apartments, but \tupair priority targeting reaches more properties and census tracts.

Table~\ref{tab:geographic-coverage} shows the comparison among the policies with a budget of 1,000 staff-hours. \tupair (both priority targeting and route optimization) reached {$70$} tracts, compared with {$30$} tracts for NEO-T-O (expanded features) and {$34$} tracts for NEO-T-O (baseline features). Tracts receiving \tupair priority outreach have higher service-weighted shares of renters (58.9\% vs. 51.6\%), vacant units (14.4\% vs. 10.9\%), and Black residents (63.3\% vs. 51.4\%) than those receiving NEO-T-O (expanded features) outreach, and the corresponding characteristics under \tupair route optimization were nearly identical.

{
\subsection{Ablation and Sensitivity Analyses}
\label{sec:robustness}
\begin{table}[t]
\centering

\small
\begin{tabular*}{\columnwidth}{@{\extracolsep{\fill}}llrr@{}}
\toprule
Ranking change & Policy & 500 h & 1{,}000 h\\
\midrule
Risk/unit for $5+$ & Priority targeting & $-63.1\%$ & $-62.6\%$\\
Risk/unit for $5+$ & Route optimization & $-63.1\%$ & $-62.6\%$\\
Risk/unit for all & Priority targeting & $-59.1\%$ & $-60.5\%$\\
Value per property & Priority targeting & $-27.4\%$ & $-22.5\%$\\
\bottomrule
\end{tabular*}
\caption{Percentage change in observed filings per 100 realized staff-hours relative to the original T2 yield of the same policy at the same budget. We reselected properties and recomputed routes for each comparison.}
\label{tab:ablation}
\end{table}

\paragraph{What drives the gain?}
To separate the effects of predicting counts and ranking by value per unit, we tested the alternative rankings in Table~\ref{tab:ablation}. The first two rows replace predicted counts with the probability of any filing for properties with at least five units and retain the small-property rule. The third ranks all properties by filing probability per unit, without screening small properties. The last keeps predictions and eligibility fixed but drops division by unit count. As we can see from the table, both aspects are important --- each change lowered yield substantially.%

\paragraph{Small-property eligibility.}
To check whether the gains depend on the 90th-percentile risk cutoff for small properties, we also tested the 80th and 95th percentiles. At 5{,}000 hours and six minutes per unit, gains over NEO-T-O ranged from 8.1\% to 10.5\% across the three cutoffs.
\par}

\section{Discussion and Conclusion}
\label{sec:discussion}

Prior work by \citet{Mashiat_DiChristofano_Fowler_Das_2024} has shown that the value of improved eviction prediction must be evaluated through its downstream consequences. %
The downstream decision involves where to focus outreach, so that information and resources can be provided to at-risk households. The approach reported in that work was a first attempt at using improved predictions to improve outreach. In largely focusing on properties where an eviction would occur with high confidence, the NEO-T-O method also ended up focusing heavily on properties with very high unit counts.

A central contribution of this paper is to show that a more informed strategy can improve outreach efficiency by a substantial margin, close to {$50\%$} when outreach resources are scarce. Our proposed policy, \tupair, has two main differences from prior work in that it (1) forecasts eviction counts in high unit properties, rather than just whether there will be an eviction, and (2) prioritizes properties based on ``bang for the buck'' in terms of time spent canvassing per predicted future eviction instead of simply on the predicted risk of at least one filing occurring at that property. \tupair deliberately uses different evidence where regression and classification models have different strengths: regression-predicted filing counts for properties with at least five units and a calibrated precision rule for two-to-four-unit properties. This substantially changes the top of the outreach list.

The allocation rule also changes the geographic footprint of outreach in important ways. When \tupair priority targeting and NEO-T-O with expanded features spend about the same amount of time canvassing apartments, \tupair reaches roughly ten times as many properties and substantially more census tracts, and the tracts it reaches have higher shares of renters, vacant units, and Black residents.
Modeling choices have substantive distributional consequences even when the underlying predictions are tenant-unaware. These findings do not, however, demonstrate fairness or efficacy in preventing filings; such claims would require resident-level process measures and prospective field evaluation.

It is worth noting several limitations of our results. The evaluation is a retrospective simulation in one metropolitan area, and its primary outcome is observed filing records associated with selected properties, not successful tenant contact, assistance uptake, prevented displacement, or improved housing stability. We also make several simplifying assumptions about service time (a flat six minutes for each unit) and travel time. The two-to-four-unit component is a heuristic calibrated on T1 outcomes whose precision may drift, and properties outside the top decile receive no unit-aware priority.
In our study of one metropolitan area, there is limited benefit to route optimization over priority targeting, due to the spatial clustering of high priority properties. In such areas, the benefits of giving canvassers simple ranked lists rather than optimized routes in terms of simplicity and robustness would  outweigh the efficiency gains of route optimization. To what extent this is true across other geographies is an open question.
A field study should measure contact rates, assistance uptake, tenant experience, and filing or displacement outcomes, estimate service and travel time empirically, and periodically recalibrate the small-property rule.

A final takeaway: tenant-unaware outreach policies can help local housing advocates direct eviction prevention outreach without scoring individual tenants, but ranking properties by filing risk alone misaligns the optimization goal with the prediction one. \tupair addresses this mismatch with a unit-aware priority score, demonstrating that, for capacity-constrained social-service deployment, how predictions are translated into decisions can matter as much as the predictions themselves.

\section*{Acknowledgments}
This work was supported by NSF awards 2533162 and 2312794 and by a Project AI Evidence (PAIE) pilot grant from the Abdul Latif Jameel Poverty Action Lab (JPAL) at MIT. We also thank the various community partners who helped conceptualize the challenges facing the delivery of homeless services, as well as their ongoing efforts to support local families.

\bibliography{references}

\clearpage
\appendix
\section{Model and Optimization Details}
\label{app:model-optimization-details}
\begin{table*}[ht]
\centering
\small
\setlength{\tabcolsep}{4pt}
\renewcommand{\arraystretch}{1.08}
\begin{tabular*}{\textwidth}{
  @{\extracolsep{\fill}}
  p{0.19\textwidth}
  p{0.34\textwidth}
  p{0.39\textwidth}
  @{}
}
\toprule
\textbf{Data source} &
\textbf{Primary information} &
\textbf{Use in the analysis} \\
\midrule
Eviction-court records
& Filing dates, properties, attorneys, plaintiffs, and filing parties
& Classification and count outcomes; property filing histories; filing
dynamics; attorney and plaintiff relationships \\
Parcel, assessment, and geographic records
& Unit counts, property characteristics, addresses, and coordinates
& Property universe, service-time calculation, property predictors, and
travel-distance estimation \\
Ownership and housing-status records
& Owners, portfolios, transfers, foreclosures, and vacancy indicators
& Owner and portfolio predictors, ownership networks, and housing-status
features \\
ACS neighborhood context
& Demographic, housing, tenure, and socioeconomic characteristics
& Neighborhood predictors and descriptive geographic-coverage analysis \\
\bottomrule
\end{tabular*}
\caption{Administrative and public data sources used for prediction and
outreach evaluation.}
\label{tab:supp-data-sources}
\end{table*}

\subsection{Feature Inventory}
\label{app:feature-inventory}

Table~\ref{tab:feature-inventory} summarizes the feature families in the full
specification. Features that depend on ownership are reconstructed for each
feature window using the historical ownership timeline.

\begin{table*}[ht]
\centering
\footnotesize
\setlength{\tabcolsep}{5pt}
\renewcommand{\arraystretch}{1.08}

\begin{tabular}{p{0.28\textwidth} r p{0.57\textwidth}}
\toprule
\textbf{Feature family} & \textbf{Count} & \textbf{Description} \\
\midrule
Census/ACS context
& 24
& Neighborhood demographic, socioeconomic, and housing context. \\

Historical property filings
& 17
& Total filing count, twelve monthly counts, and four quarterly counts. \\

Basic property characteristics
& 6
& Unit count and other parcel- or building-level characteristics. \\

Additional property filing dynamics
& 3
& Recent filing behavior, including recency and changes in activity. \\

Core ownership characteristics
& 23
& Portfolio, entity, location, occupancy, and ownership-history measures. \\

Owner--attorney network
& 5
& Prior relationships with attorneys, including high-volume attorney use. \\

Owner--plaintiff network
& 4
& Filing relationships between owners and named plaintiffs. \\

Additional owner filing dynamics
& 3
& Recent changes in filing activity across an owner's portfolio. \\

Owner velocity and pro se behavior
& 4
& Filing velocity and the owner's observed use of representation. \\

Neighborhood and spatial portfolio
& 18
& Neighborhood exposure and geographic concentration or dispersion of
the owner's portfolio. \\

Property-distress and network measures
& 10
& Foreclosure, transfer, vacancy, distressed-source, and network
centrality measures. \\
\midrule
\textbf{Total}
& \textbf{117}
& \\
\bottomrule
\end{tabular}

\caption{Feature-family inventory for the full prediction specification.}
\label{tab:feature-inventory}
\end{table*}

The restricted specification contains 50 predictors drawn from these families:
24 Census/ACS variables, 17 historical property-filing variables, the number
of units, and eight basic owner variables representing portfolio size, entity
status, ownership location, owner occupancy, and top-25 or top-50 attorney-use
indicators. The restricted specification is used as a sensitivity comparison.

\paragraph{Classification model.}
The XGBoost classifier was tuned over 32 hyperparameter settings using
five-fold shuffled stratified cross-validation on the training period. The
selection criterion was mean cross-validated PR-AUC. The search grid was
\texttt{max\_depth} $\in\{3,5\}$,
\texttt{learning\_rate} $\in\{0.05,0.1\}$,
\texttt{n\_estimators} $\in\{100,300\}$,
\texttt{scale\_pos\_weight} $\in\{1,5\}$, and
\texttt{gamma} $\in\{0,0.1\}$, producing 32 combinations.
For the full-feature classifier, the selected specification used the
\texttt{binary:logistic} objective,
\texttt{logloss} evaluation metric, and histogram tree method, with
\texttt{max\_depth=5}, \texttt{learning\_rate=0.05},
\texttt{n\_estimators=100}, \texttt{gamma=0},
\texttt{scale\_pos\_weight=1}, and \texttt{random\_state=42}.

\paragraph{Count-regression model.}
The XGBoost count model was tuned over 16 hyperparameter settings using
five-fold shuffled cross-validation on the training period, with mean
absolute error as the selection criterion. The search grid was
\texttt{max\_depth} $\in\{3,5\}$,
\texttt{learning\_rate} $\in\{0.05\}$,
\texttt{n\_estimators} $\in\{100,300\}$,
\texttt{gamma} $\in\{0,0.1\}$, and
\texttt{min\_child\_weight} $\in\{1,5\}$, producing 16 combinations.
Both the restricted- and full-feature count models selected the same
specification, using the \texttt{count:poisson} objective,
\texttt{poisson-nloglik} evaluation metric, and histogram tree method, with
\texttt{max\_depth=5}, \texttt{learning\_rate=0.05},
\texttt{n\_estimators=300}, \texttt{gamma=0.1},
\texttt{min\_child\_weight=1}, and \texttt{random\_state=42}.

\paragraph{Common route and travel-time convention.}
Because no office or operational depot location is observed, every policy uses
the same open-route convention. Travel to the first selected property and
travel from the final selected property are assigned zero cost. Travel between
properties is calculated from geographic coordinates. The inherited
piecewise travel-time function assigns speeds of 4 miles per hour for the
first mile, 15 miles per hour for the next three miles, 30 miles per hour for
the next five miles, and 55 miles per hour beyond nine miles. Service time is
fixed at six minutes for each unit in every selected property.

\paragraph{Select-then-route implementation.}
Properties are sorted in descending policy-score order, with property
identifier used as a deterministic tie-breaker. An uncapped binary search uses
an open nearest-neighbor route with Haversine distances to identify a
candidate feasible prefix. The selected prefix is then ordered using a
single-vehicle OR-Tools traveling-salesperson solver under the common
open-route convention. The final route objective uses WGS84 geodesic
distances.

Final staff-hours are calculated using unrounded route travel time plus six
minutes for every unit in the selected properties. If the final routed prefix
exceeds the budget, the lowest-ranked property is removed and the route is
evaluated again. The next larger ranked prefix is also explicitly evaluated
and retained only when its final routed time remains within the budget. Every
reported select-then-route solution therefore satisfies its stated budget
under the final route calculation.

\paragraph{Route-optimization implementation.}
TUPaIR route optimization uses the 5,000 eligible properties with the highest
unit-aware priority scores as its candidate pool, with property identifier
used as a deterministic tie-breaker. The additive reward for property $i$ is $v_i=u_i s_i$, where $s_i$ is the unit-aware priority score defined in the main paper. Thus, the reward is the regression-predicted filing count for a property with at least five units and the locked unit-band filing probability for an eligible property with two to four units. This differs from adding the per-unit score $s_i$ once per property.

The OR-Tools prize-collecting routing heuristic jointly selects properties and
their open-route visit order subject to the travel-plus-service budget. The optimization is initialized with the ordered TUPaIR priority-targeting
route restricted to properties in the 5,000-property candidate pool. If
conservative integer-second rounding makes this restricted route infeasible,
the lowest-ranked candidates are removed until it becomes feasible. OR-Tools
represents each property reward as
$\widetilde{v}_i=\max\{1,\operatorname{round}(10^6v_i)\}$.
The returned route is required to collect no less property-level reward than
this feasible warm start, up to the $10^{-6}$ prize discretization.

For the optimization constraint, each travel-plus-destination-service arc is
rounded upward to an integer number of seconds, while the available staff-hour
budget is rounded downward to integer seconds. These choices make the encoded
constraint conservative. Each returned route is subsequently evaluated using
unrounded travel and service time and is rejected if its realized total
exceeds the stated budget.

The routing heuristic uses
\texttt{PARALLEL\_CHEAPEST\_INSERTION} for initialization,
\texttt{GUIDED\_LOCAL\_SEARCH} for local improvement, and one search worker.
Each evaluation period and staff-hour budget receives a 20-second solver time
limit. The resulting routes are therefore time-limited heuristic solutions
rather than certified global optima.

\paragraph{Routing reproducibility checks.}
For each of the ten combinations of two evaluation windows and five budget
levels, a second 20-second solve produced identical selected properties and
route orders. Increasing the solver limit from 20 to 60 seconds also left the
T2 500- and 1,000-hour selected properties, route orders, predicted rewards,
and realized outcomes unchanged.
\section{Prediction Diagnostics}
\label{app:prediction-diagnostics}

Table~\ref{tab:large-property-predictive-performance} reports predictive
performance separately by property size and feature specification.

\begin{table*}[!t]
\centering
\scriptsize
\setlength{\tabcolsep}{2.5pt}
\renewcommand{\arraystretch}{1.12}

\sisetup{
    detect-weight=true,
    detect-inline-weight=math,
    group-separator={,},
    group-minimum-digits=4
}

\begin{adjustbox}{max width=\textwidth}
\begin{tabular}{
    @{}
    ll
    S[table-format=4.0]
    *{4}{S[table-format=1.3]}
    *{2}{S[table-format=1.2]}
    S[table-format=2.3]
    S[table-format=1.3]
    *{2}{S[table-format=1.2]}
    S[table-format=2.3]
    S[table-format=1.3]
    @{}
}
\toprule
\multirow{3}{*}{Property size}
& \multirow{3}{*}{Feature set}
& \multicolumn{1}{c}{\multirow{3}{*}{$n$}}
& \multicolumn{4}{c}{Classification}
& \multicolumn{8}{c}{Count regression} \\
\cmidrule(lr){4-7}
\cmidrule(l){8-15}
&
&
& \multicolumn{2}{c}{T1}
& \multicolumn{2}{c}{T2}
& \multicolumn{4}{c}{T1}
& \multicolumn{4}{c}{T2} \\
\cmidrule(lr){4-5}
\cmidrule(lr){6-7}
\cmidrule(lr){8-11}
\cmidrule(l){12-15}
&
&
& {PR-AUC} & {ROC-AUC}
& {PR-AUC} & {ROC-AUC}
& {Obs.} & {Pred.} & {MSE} & {$R^2$}
& {Obs.} & {Pred.} & {MSE} & {$R^2$} \\
\midrule

All 5+
& Restricted (50) & 3719
& 0.803 & 0.906
& 0.795 & 0.907
& 1.15 & 1.11 & 5.743 & 0.736
& 1.14 & 1.08 & {\bfseries 4.711} & {\bfseries 0.781} \\

& Full (117) & 3719
& {\bfseries 0.809} & {\bfseries 0.914}
& {\bfseries 0.799} & {\bfseries 0.913}
& 1.15 & 1.12 & {\bfseries 5.494} & {\bfseries 0.748}
& 1.14 & 1.08 & 4.984 & 0.769 \\

\addlinespace[3pt]

5--9 units
& Restricted (50) & 1727
& 0.227 & 0.796
& 0.301 & 0.849
& 0.07 & 0.09 & 0.119 & 0.032
& 0.08 & 0.08 & {\bfseries 0.110} & {\bfseries 0.160} \\

& Full (117) & 1727
& {\bfseries 0.261} & {\bfseries 0.828}
& {\bfseries 0.344} & {\bfseries 0.851}
& 0.07 & 0.09 & {\bfseries 0.113} & {\bfseries 0.077}
& 0.08 & 0.08 & 0.113 & 0.135 \\

\addlinespace[3pt]

10--49 units
& Restricted (50) & 1319
& 0.654 & 0.833
& 0.649 & 0.827
& 0.52 & 0.51 & {\bfseries 0.987} & {\bfseries 0.443}
& 0.46 & 0.49 & 0.938 & 0.417 \\

& Full (117) & 1319
& {\bfseries 0.658} & {\bfseries 0.846}
& {\bfseries 0.665} & {\bfseries 0.849}
& 0.52 & 0.53 & 1.123 & 0.366
& 0.46 & 0.50 & {\bfseries 0.893} & {\bfseries 0.445} \\

\addlinespace[3pt]

50+ units
& Restricted (50) & 673
& 0.937 & 0.878
& {\bfseries 0.924} & {\bfseries 0.871}
& 5.16 & 4.88 & 29.499 & 0.695
& 5.18 & 4.81 & {\bfseries 23.911} & {\bfseries 0.750} \\

& Full (117) & 673
& {\bfseries 0.940} & {\bfseries 0.884}
& 0.921 & 0.868
& 5.16 & 4.93 & {\bfseries 27.866} & {\bfseries 0.712}
& 5.18 & 4.77 & 25.500 & 0.733 \\

\bottomrule
\end{tabular}
\end{adjustbox}

\caption{Classification and count-regression performance for properties with
at least five units, stratified by property size and feature set.}
\label{tab:large-property-predictive-performance}
\end{table*}

\begin{figure*}[!t]
\centering
\includegraphics[width=\textwidth]
{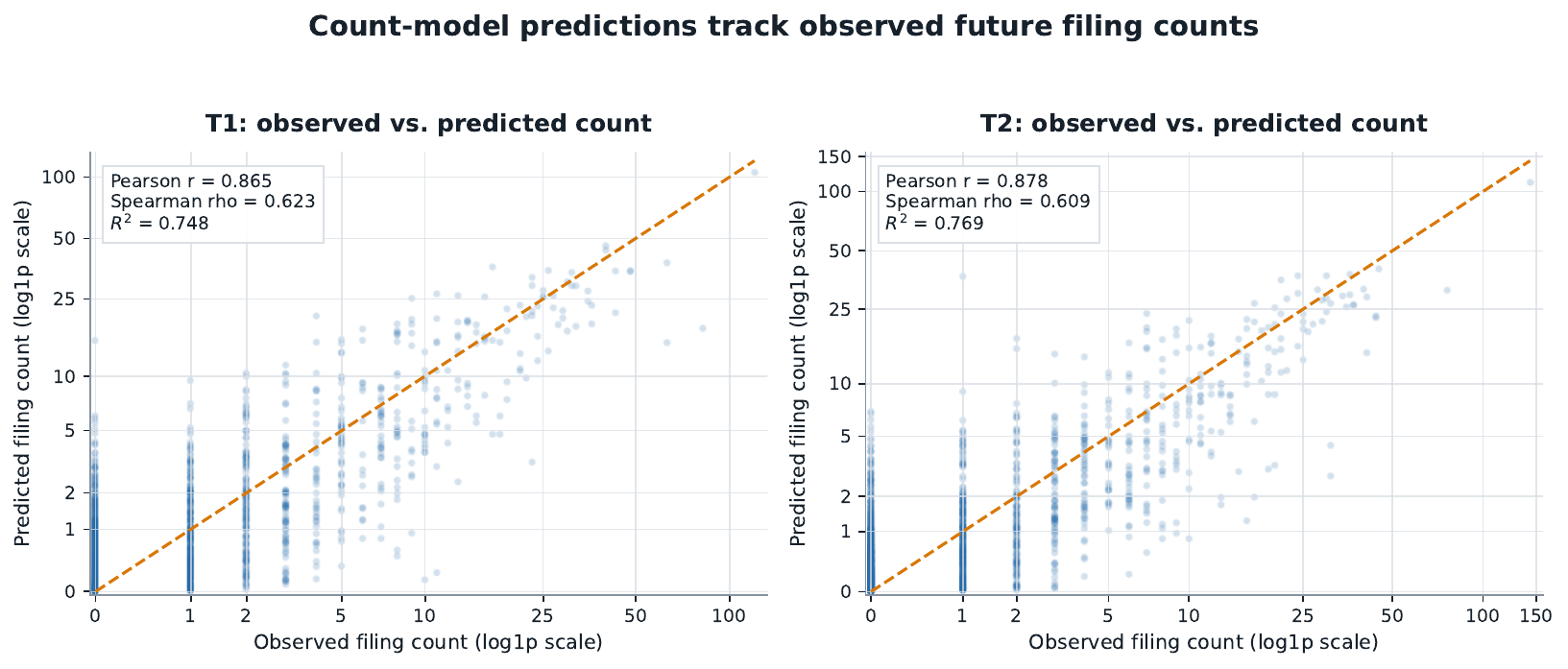}
\caption{Observed versus predicted six-month eviction filing counts for
properties with at least five units. Predicted and observed counts were
strongly correlated in T1 ($r=0.865$) and T2 ($r=0.878$).}
\label{fig:observed-versus-predicted-counts}
\end{figure*}
\section{Location-Shuffle Results}
\label{app:location-shuffle-results}
\newcommand{\result}[3]{\shortstack{#1\\{\scriptsize[#2, #3]}}}
We tested whether TUPaIR would still outperform NEO-T-O if the same St.\ Louis properties were in different locations. For each shuffle, we randomly reassigned the 31,360 properties among their existing locations, using each location once. Each property kept its recorded filings, unit count, and prediction scores. All four policies selected properties and planned their routes on the same shuffled map. We repeated this procedure 100 times.
\begin{table*}[t]
\centering
\small
\setlength{\tabcolsep}{2pt}
\renewcommand{\arraystretch}{1.3}
\begin{tabular*}{\textwidth}{@{\extracolsep{\fill}}lrcccc@{}}
\toprule
Period & Hours & \shortstack{NEO-T-O\\(baseline features)} & \shortstack{NEO-T-O\\(expanded features)} & \shortstack{TUPaIR\\route optimization} & \shortstack{TUPaIR\\priority targeting}\\
\midrule
T1 & 500 & \result{105.868}{104.635}{109.015} & \result{112.625}{112.305}{112.860} & \result{154.521}{152.927}{157.326} & \result{\textbf{156.177}}{154.814}{157.441} \\
T1 & 1,000 & \result{102.291}{102.144}{102.475} & \result{98.386}{98.260}{98.545} & \result{136.523}{135.771}{137.464} & \result{\textbf{137.653}}{137.334}{137.983} \\
T1 & 2,500 & \result{85.299}{85.225}{85.372} & \result{83.170}{83.098}{83.234} & \result{99.067}{98.983}{99.128} & \result{\textbf{99.091}}{99.041}{99.184} \\
T1 & 5,000 & \result{65.550}{65.517}{65.589} & \result{65.846}{65.815}{65.892} & \result{\textbf{71.875}}{71.829}{71.930} & \result{71.874}{71.828}{71.929} \\
T1 & Ref. & \result{41.129}{41.106}{41.168} & \result{42.080}{42.065}{42.094} & \result{\textbf{44.024}}{44.007}{44.041} & \result{43.239}{43.224}{43.254} \\
\midrule
T2 & 500 & \result{89.468}{89.320}{89.618} & \result{100.751}{100.505}{101.023} & \result{149.047}{148.025}{149.535} & \result{\textbf{149.079}}{148.602}{149.587} \\
T2 & 1,000 & \result{90.436}{90.210}{91.804} & \result{88.231}{88.124}{88.361} & \result{130.370}{129.814}{130.714} & \result{\textbf{130.534}}{130.319}{130.716} \\
T2 & 2,500 & \result{83.332}{83.270}{83.402} & \result{78.677}{78.553}{78.756} & \result{95.572}{95.443}{95.723} & \result{\textbf{95.764}}{95.607}{95.890} \\
T2 & 5,000 & \result{63.843}{63.808}{63.879} & \result{63.425}{63.383}{63.460} & \result{\textbf{69.592}}{69.568}{69.624} & \result{69.586}{69.561}{69.623} \\
T2 & Ref. & \result{39.994}{39.981}{40.009} & \result{40.822}{40.810}{40.835} & \result{\textbf{43.258}}{43.244}{43.275} & \result{42.100}{42.087}{42.115} \\
\bottomrule
\end{tabular*}
\caption{Recorded eviction filings reached per 100 estimated staff-hours, averaged across 100 shuffled maps. For each shuffle, we randomly assigned the 31,360 properties to existing St. Louis locations, using each location once. Each property kept its recorded filings, apartment count, and risk score. All four policies then planned their routes on that same shuffled map. Confidence intervals show the middle 95\% of results across the 100 shuffled maps. Bold marks the highest mean in each row. Ref. is the full risk-score budget, recalculated for each map.}
\label{tab:location-shuffles}
\end{table*}

\end{document}